\documentclass[conference]{IEEEtran}
\IEEEoverridecommandlockouts

\usepackage{cite}
\usepackage{amsmath,amssymb}
\usepackage{graphicx}
\usepackage{booktabs}
\usepackage{textcomp}
\usepackage{xcolor}
\usepackage[hidelinks]{hyperref}
\usepackage{url}
\usepackage{orcidlink}
\def\BibTeX{{\rm B\kern-.05em{\sc i\kern-.025em b}\kern-.08em
    T\kern-.1667em\lower.7ex\hbox{E}\kern-.125em X}}

\newcommand{\var}[1]{\texttt{#1}}
\newcommand{\x}{\ensuremath{\times}}

\begin{document}

\title{When Does the Hardware CRC Unit Pay Off?\\
Cycle-Accurate Comparison with Lookup-Table and\\
Sliced Software CRC on the STM32L432KC}

\author{\IEEEauthorblockN{Eric Fischer}
\IEEEauthorblockA{Electronic Engineering Lab,\\Leipzig University of Applied Sciences\\Leipzig, Germany\\eric.fischer@htwk-leipzig.de}
\and
\IEEEauthorblockN{Gerold Bausch\orcidlink{0009-0009-3803-4031}}
\IEEEauthorblockA{Electronic Engineering Lab\\
  Leipzig University of Applied Sciences\\
  Leipzig, Germany\\
  gerold.bausch@htwk-leipzig.de}}
\maketitle

\begin{abstract}
Many STM32 microcontrollers contain a configurable CRC unit, but published comparisons with software implementations are scarce, often use a bit-by-bit software reference, and cover only CRC-32. We measure CRC-32, CRC-16/MODBUS and CRC-8 on an STM32L432KC (Arm Cortex-M4F running at 80\,MHz) with the DWT cycle counter, for block sizes from 4 to 4096 bytes. Each algorithm is implemented in software (bitwise, lookup table, slicing-by-4) and in hardware (CPU access, unrolled CPU access, DMA). With a preconfigured peripheral, the hardware is faster than the fastest software variant from the smallest measured block of 4 bytes on (1.2--1.6\x). It exceeds a factor of 2 from 16 bytes for CRC-32 and CRC-16 and from 32 bytes for CRC-8. At 4096 bytes the speedup over slicing-by-4 is 4.6\x{} (CRC-32), 4.8\x{} (CRC-16) and 3.0\x{} (CRC-8); over a plain lookup table it is 7.9\x, 8.7\x{} and 4.5\x. The smaller gain for the non-reflected CRC-8 results from the missing input bit reversal and from byte-wise DMA transfers. A linear run-time model $T(n)=a+bn$ reproduces all measurements at multiples of four bytes exactly and yields crossover points between variants. All measurements assume a best case (warm cache, data in SRAM, no interrupts, peripheral already configured); the cost of reconfiguring the peripheral and of the CPU load during DMA is not measured.
\end{abstract}


\section{Introduction}
Cyclic redundancy checks (CRCs) are a standard means of detecting data errors in embedded systems. They are required in many applications, for example to protect communication protocols (such as Modbus, Ethernet or CAN), to verify firmware images and program memory (bootloaders, self-tests), and to guard configuration data in non-volatile memory.

On a microcontroller there are two basic ways to compute a CRC: (a) a software implementation or (b) a dedicated CRC hardware unit. With the hardware unit, the data can be written by the CPU itself or be fed to the peripheral by DMA. The options differ in execution time, memory demand (lookup tables in software) and configuration effort, and which one is best depends on block length and algorithm. Many STM32 microcontrollers include a configurable CRC unit, and the application note of the vendor reports a speedup of about 60\x{} for it \cite{an4187}. This number refers to a bit-by-bit software loop, whereas production code usually uses a lookup table or, on larger cores, slicing.

This paper investigates which method is best suited, in particular with respect to speed and resource consumption (execution time and memory; the CPU load during DMA operation is not measured). The investigation uses an STM32L432KC with an Arm Cortex-M4F core. It answers three questions: (i) from which block length is the CRC peripheral faster than a realistic software implementation, (ii) how does this depend on the algorithm, and (iii) how do CPU and DMA access compare. We make the following contributions:
\begin{itemize}
\item Cycle-accurate measurements of CRC-32, CRC-16/MODBUS and CRC-8 for 12 block sizes between 4 and 4096 bytes, with three software and three hardware variants each.
\item A software reference that includes slicing-by-4 for all three algorithms, so that the hardware speedup is not overstated by a weak baseline.
\item A linear run-time model with fixed and per-byte costs that explains all measured values at multiples of four bytes and gives crossover points.
\item The complete, self-tested benchmark source code (MIT license).
\end{itemize}

\section{Background and Related Work}
\subsection{The STM32 CRC unit}
The CRC unit of the STM32L4 family (RM0394 \cite{rm0394}) has a programmable polynomial of 7, 8, 16 or 32 bits, a programmable initial value, optional bit reversal of input (byte, half-word or word granularity) and output, and a data register \texttt{CRC->DR}. According to the reference manual, a write takes 4, 2 or 1 AHB cycles for a 32-, 16- or 8-bit block, and an input buffer allows the next write to be issued immediately \cite{rm0394}. The unit has no final XOR value; for CRC-32 the output must be inverted in software.

\subsection{Prior work}
ST's application note AN4187 \cite{an4187} measures an STM32F37x at 8\,MHz and reports 78\,094 clock cycles in software against 1\,287 cycles with the peripheral for 256 words (about 60\x). The software reference is the bitwise loop; lookup-table-based or sliced variants are not compared.

Song and Liu \cite{songliu} compare software and hardware CRC-32 on STM32H743I devices for random data of 20 to 1500 bytes (Keil, 1\,$\mu$s time base). The hardware, called through the HAL, is faster at all lengths: 12--43\x{} without optimization and 2.7\x{} (20 bytes) to 10.2\x{} (1500 bytes) at \texttt{-O2}, where bitwise software and a 1\,KB table perform equally. Their study covers CRC-32 only, has no slicing and no DMA path, starts at 20 bytes, and gives no run-time model.

A 2018 blog post \cite{eeworld} on the same microcontroller as ours searches a buffer for a sync header by computing a CRC-16 over nine bytes at every position. With compiler optimization the lookup-table-based software (159\,ms) is faster than the HAL-based hardware version (186\,ms). This is a single data point (9 bytes) for an application, includes the HAL call overhead and was not peer reviewed.

On the software side, slicing-by-$k$ processes $k$ bytes per iteration using $k$ lookup tables \cite{kounavis}; recent work such as Chorba \cite{chorba} targets x86-64 and ARMv8. SEGGER advertises a software library whose performance is ``comparable to hardware-accelerated algorithms'' \cite{segger}, but without published numbers.

To the best of our knowledge, the sources above do not cover short blocks down to the word size, CRC-16 and CRC-8 together with CRC-32, slicing for all of them, a DMA path, and a model that predicts crossover points. We do not claim novelty beyond this gap.

\section{Method}
\subsection{Algorithms and variants}
Table~\ref{tab:algs} lists the three algorithms. CRC-32 and CRC-16/MODBUS are \emph{reflected}, i.e., each data byte is processed LSB first and the result is bit-reversed (RefIn/RefOut in the parameter model of Williams \cite{williams}); the STM32 reference manual calls the corresponding hardware feature \emph{bit reversal}. CRC-8 (polynomial 0x07, as used for SMBus PEC) is not reflected. Each algorithm is implemented in the variants of Table~\ref{tab:vars}. Both \var{table} and \var{slice4} use lookup tables: \var{table} one 256-entry table, \var{slice4} four. The software variants are portable C and run unchanged on a host PC for verification.

\begin{table}[t]
\caption{CRC algorithms}
\label{tab:algs}
\centering\footnotesize
\setlength{\tabcolsep}{2pt}
\resizebox{\columnwidth}{!}{%
\begin{tabular}{lllccl}
\toprule
Algorithm & Poly & Init & Refl. & XorOut & Check\\
\midrule
CRC-32 & 0x04C11DB7 & FFFFFFFF & yes & FFFFFFFF$^{a}$ & CBF43926\\
CRC-16/MODBUS & 0x8005 & FFFF & yes & none & 4B37\\
CRC-8 (SMBus) & 0x07 & 00 & no & none & F4\\
\bottomrule
\end{tabular}}\\[2pt]
{\scriptsize $^{a}$Applied in software; the hardware has no final XOR. Check value for ``123456789''.}
\end{table}

\begin{table}[t]
\caption{Implemented variants and table memory (RAM)}
\label{tab:vars}
\centering\footnotesize
\setlength{\tabcolsep}{3pt}
\begin{tabular}{ll}
\toprule
Variant & Description / table memory (CRC-32, -16, -8)\\
\midrule
\var{bitwise} & Software, bit-by-bit loop; no table\\
\var{table} & Software, byte-wise lookup table; 1\,KB, 512\,B, 256\,B\\
\var{slice4} & Software, slicing-by-4; 4\,KB, 2.5\,KB, 1.25\,KB$^{b}$\\
\var{hw\_cpu} & Peripheral, CPU writes word by word to \texttt{CRC->DR}\\
\var{hw\_x4} & as \var{hw\_cpu}, loop unrolled four times\\
\var{hw\_dma} & Peripheral, DMA1 channel 1, memory-to-memory\\
\bottomrule
\multicolumn{2}{l}{\scriptsize $^{b}$Four slice tables plus the single lookup table used for the remaining bytes.}
\end{tabular}
\end{table}

For the reflected algorithms the hardware is configured with word-wise input reversal and output reversal enabled; for CRC-16 the result is masked to 16 bits and for CRC-32 inverted. The non-reflected CRC-8 has no input reversal, but a little-endian word holds the first data byte in its lowest byte, while the unit processes a word MSB first. The CPU therefore swaps every word with \texttt{\_\_REV()} before writing it, and the DMA has to transfer byte by byte. Remaining bytes (length not a multiple of four) are written as byte accesses.

\subsection{Measurement setup}
All results come from one NUCLEO-L432KC board (STM32L432KC, Cortex-M4F) at 80\,MHz from the internal oscillator at 3.3\,V. \texttt{FLASH->ACR} reads \texttt{0x00000604}: four wait states, instruction and data cache on, prefetch off. The code was built with GNU Tools for STM32 14.3.rel1 at \texttt{-O2}. Software tables and the 4096-byte test buffer reside in SRAM, the code runs from flash through the instruction cache. The peripheral registers are accessed directly. The vendor's HAL (\texttt{HAL\_CRC\_Calculate()}) offers the same functionality with a simpler call, but it was deliberately not used: it adds overhead per call (handle and state handling), which would blur the comparison of the hardware itself. The size of this overhead was not quantified.

Time is measured with the DWT cycle counter (\texttt{DWT->CYCCNT}) per function call, including the reset of the CRC unit. Polynomial, initial value and polynomial size are set once before each algorithm and are not counted. Every variant and block size is measured 16 times with interrupts disabled; the minimum is reported. The overhead of an empty call through a function pointer (4 cycles) is subtracted. Block sizes are 4, 6, 8, 13, 16, 32, 64, 128, 256, 512, 1024 and 4096 bytes; 6 and 13 bytes test the handling of remaining bytes. Data are pseudo-random (xorshift32) in a 4-byte-aligned buffer. For DMA the CPU polls the transfer-complete flag, so the measurement is the wall-clock time to the result, not the CPU load.

Before each measurement, every variant is checked against the check value of the string ``123456789'' and against the bitwise software reference for lengths of 4, 16, 64, 1024, 4096 and 5 to 7 bytes. All 18 variant tests passed. The software variants were additionally compared on a host for all lengths from 0 to 600 bytes at four start offsets.

\subsection{Derived quantities}
The \emph{speedup} is the cycle count of the fastest software variant divided by that of the fastest hardware variant at the same block size. The \emph{per-byte cost} $b$ is the cycle difference between 1024 and 4096 bytes divided by 3072. For block sizes that are multiples of four, the run time is modeled as
\begin{equation}
T(n)=a+b\,n,
\end{equation}
where $a$ is obtained as $T(4)-4b$. The crossover length between two variants is $n^*=(a_1-a_2)/(b_2-b_1)$.

\section{Results}
\subsection{Cycles per call}
\begin{figure}[t]
\centering
\includegraphics[width=\columnwidth]{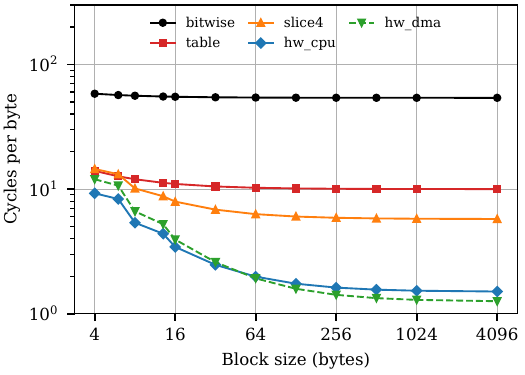}
\caption{CRC-32: cycles per byte versus block size (log--log).}
\label{fig:cpb}
\end{figure}

Table~\ref{tab:crc32} gives the CRC-32 results; Fig.~\ref{fig:cpb} shows the cost per byte. Software costs per byte are nearly constant, whereas for the hardware variants the fixed cost is amortized only for longer blocks. The curves flatten above about 256 bytes. Results for CRC-16/MODBUS are nearly identical in hardware (same cycle counts) and slightly slower in software; the complete data for all three algorithms are listed in the appendix.

\begin{table}[t]
\caption{CRC-32: cycles per call (best case, 80\,MHz). Speedup = best software / best hardware.}
\label{tab:crc32}
\centering\footnotesize
\setlength{\tabcolsep}{2.2pt}
\begin{tabular}{rrrrrrrr}
\toprule
& \multicolumn{3}{c}{Software} & \multicolumn{3}{c}{Hardware} &\\
\cmidrule(lr){2-4}\cmidrule(lr){5-7}
Bytes & \var{bitw.} & \var{table} & \var{slice4} & \var{hw\_cpu} & \var{hw\_x4} & \var{hw\_dma} & Speedup\\
\midrule
4 & 233 & 56 & 58 & 37 & 51 & 48 & 1.5\\
6 & 341 & 76 & 79 & 50 & 64 & 64 & 1.5\\
8 & 449 & 96 & 81 & 43 & 57 & 53 & 1.9\\
13 & 719 & 146 & 114 & 57 & 71 & 68 & 2.0\\
16 & 881 & 176 & 127 & 55 & 72 & 63 & 2.3\\
32 & 1745 & 336 & 219 & 79 & 96 & 83 & 2.8\\
64 & 3473 & 656 & 403 & 127 & 144 & 123 & 3.3\\
128 & 6929 & 1296 & 771 & 223 & 240 & 203 & 3.8\\
256 & 13841 & 2576 & 1507 & 415 & 432 & 363 & 4.2\\
512 & 27665 & 5136 & 2979 & 799 & 816 & 683 & 4.4\\
1024 & 55313 & 10256 & 5923 & 1567 & 1584 & 1323 & 4.5\\
4096 & 221201 & 40976 & 23587 & 6175 & 6192 & 5163 & 4.6\\
\bottomrule
\end{tabular}
\end{table}

Table~\ref{tab:cpb} shows the asymptotic cost per byte at 4096 bytes for all algorithms. In hardware, CRC-32 and CRC-16 are identical (6175 and 5163 cycles for CPU and DMA access); the polynomial size costs nothing. The measured 6 (CPU) and 5 (DMA) cycles per word are above the 4 AHB cycles per word stated by the manufacturer, so the peripheral is the bottleneck. Unrolling the CPU loop does not change the slope and is slower for short blocks because of the additional set-up work. For the non-reflected CRC-8, the CPU needs 8 cycles per word (7 when unrolled) because of the byte swap, and the byte-wise DMA is the slowest hardware path with 5 cycles per byte.

\begin{table}[t]
\caption{Cycles per byte at 4096 bytes}
\label{tab:cpb}
\centering\footnotesize
\begin{tabular}{lrrr}
\toprule
Variant & CRC-32 & CRC-16/MODBUS & CRC-8\\
\midrule
\var{bitwise} & 54.0 & 62.0 & 62.0\\
\var{table} & 10.0 & 11.0 & 8.0\\
\var{slice4} & 5.8 & 6.0 & 5.3\\
\var{hw\_cpu} & 1.5 & 1.5 & 2.0\\
\var{hw\_x4} & 1.5 & 1.5 & 1.8\\
\var{hw\_dma} & 1.3 & 1.3 & 5.0\\
\bottomrule
\end{tabular}
\end{table}

\subsection{Speedup}
\begin{figure}[t]
\centering
\includegraphics[width=\columnwidth]{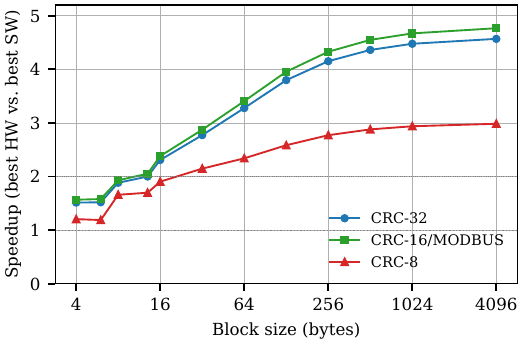}
\caption{Speedup of the fastest hardware variant over the fastest software variant versus block size.}
\label{fig:speedup}
\end{figure}

Table~\ref{tab:speedup} and Fig.~\ref{fig:speedup} show the speedup over the fastest software variant. For CRC-32 and CRC-16 the hardware wins by 1.5--1.6\x{} already at 4 bytes and exceeds 2\x{} from 16 bytes (CRC-32: exactly 2.0\x{} at 13 bytes; CRC-16: 2.05\x{} at 13 bytes). For CRC-8 the speedup is only 1.2\x{} at 4 and 6 bytes and exceeds 2\x{} from 32 bytes. At 4096 bytes the speedups are 4.6\x, 4.8\x{} and 3.0\x. Against the plain lookup table the factors at 4096 bytes are 7.9\x{} (40\,976 vs.\ 5163 cycles), 8.7\x{} and 4.5\x.

\begin{table}[t]
\caption{Speedup of the fastest hardware variant over the fastest software variant (\var{table} or \var{slice4})}
\label{tab:speedup}
\centering\footnotesize
\begin{tabular}{rccc}
\toprule
Bytes & CRC-32 & CRC-16/MODBUS & CRC-8\\
\midrule
4 & 1.51 & 1.57 & 1.21\\
6 & 1.52 & 1.58 & 1.19\\
8 & 1.88 & 1.93 & 1.66\\
13 & 2.00 & 2.05 & 1.70\\
16 & 2.31 & 2.38 & 1.90\\
32 & 2.77 & 2.87 & 2.15\\
64 & 3.28 & 3.41 & 2.34\\
128 & 3.80 & 3.96 & 2.58\\
256 & 4.15 & 4.33 & 2.77\\
512 & 4.36 & 4.55 & 2.88\\
1024 & 4.48 & 4.67 & 2.94\\
4096 & 4.57 & 4.77 & 2.98\\
\bottomrule
\end{tabular}
\end{table}

\subsection{Software baseline}
Slicing-by-4 is 1.5--1.8\x{} faster than the lookup table for long blocks (CRC-32 1.7\x, CRC-16 1.8\x, CRC-8 1.5\x). For short blocks it is not: its fixed cost is higher (about 35 vs.\ 14--16 cycles). The lookup table is faster for CRC-8 up to 6 bytes (47 vs.\ 57 cycles at 4 bytes), and for CRC-16 at 4 bytes (58 vs.\ 59). Because of this, the ``fastest software variant'' used for the speedup is \var{slice4} except for the shortest blocks.

\subsection{Run-time model and crossover points}
At multiples of four bytes, the run time is exactly linear in the block length. Table~\ref{tab:model} lists the fitted parameters; the lines reproduce all measured values at multiples of four bytes. Remaining bytes cost additional 8 cycles (1 byte) or 13 cycles (2 bytes) for \var{hw\_cpu}; the lookup table shows no such effect.

\begin{table}[t]
\caption{Model parameters $T(n)=a+bn$ (cycles; $n$ in bytes)}
\label{tab:model}
\centering\footnotesize
\begin{tabular}{lcccccc}
\toprule
& \multicolumn{2}{c}{CRC-32} & \multicolumn{2}{c}{CRC-16} & \multicolumn{2}{c}{CRC-8}\\
\cmidrule(lr){2-3}\cmidrule(lr){4-5}\cmidrule(lr){6-7}
Variant & $a$ & $b$ & $a$ & $b$ & $a$ & $b$\\
\midrule
\var{table} & 16 & 10.0 & 14 & 11.0 & 15 & 8.0\\
\var{slice4} & 35 & 5.75 & 35 & 6.0 & 36 & 5.25\\
\var{hw\_cpu} & 31 & 1.5 & 31 & 1.5 & 31 & 2.0\\
\var{hw\_x4}$^{c}$ & --- & --- & --- & --- & 50 & 1.75\\
\var{hw\_dma} & 43 & 1.25 & 43 & 1.25 & 37 & 5.0\\
\bottomrule
\multicolumn{7}{l}{\scriptsize $^{c}$Fitted only for CRC-8 and $n\ge 32$.}
\end{tabular}
\end{table}

The crossover points are summarized in Table~\ref{tab:cross}. Against the lookup table, the hardware is ahead from the first word ($n^*=1.8$ for CRC-32/16 and 2.7 for CRC-8). Against slicing-by-4, $n^*$ is negative: the hardware has both lower fixed and lower per-byte costs, so there is no crossover at all. The crossover points between software and hardware lie below the smallest measured block of 4 bytes and are therefore extrapolations; only the fact that the hardware is already ahead at 4 bytes is measured. The point where DMA overtakes CPU access (about 48 bytes) lies within the measured range and agrees with it (83 vs.\ 79 cycles at 32 bytes, 123 vs.\ 127 at 64 bytes).

\begin{table}[t]
\caption{Crossover lengths $n^*$ from the model}
\label{tab:cross}
\centering\footnotesize
\setlength{\tabcolsep}{2pt}
\begin{tabular}{lrl}
\toprule
Comparison & $n^*$ [B] & Remark\\
\midrule
CRC-32/16: \var{hw\_cpu} vs.\ \var{table} & 1.8 & HW faster from first word\\
CRC-8: \var{hw\_cpu} vs.\ \var{table} & 2.7 & HW faster from 4 B\\
all: \var{hw\_cpu} vs.\ \var{slice4} & $<0$ & no crossover\\
CRC-32/16: \var{hw\_dma} vs.\ \var{hw\_cpu} & 48 & measured first at 64 B\\
CRC-8: \var{hw\_dma} vs.\ \var{hw\_cpu} & --- & DMA never faster\\
CRC-32: \var{slice4} vs.\ \var{table} & 4.5 & measured first at 8 B\\
CRC-16: \var{slice4} vs.\ \var{table} & 4.2 & measured first at 6 B\\
CRC-8: \var{slice4} vs.\ \var{table} & 7.6 & tie at 8 B\\
\bottomrule
\end{tabular}
\end{table}

\section{Discussion}
\subsection{Why there is no break-even}
A break-even length in the classical sense does not exist for a preconfigured peripheral. The fixed cost of the hardware is about 31 cycles (CPU) or 43 cycles (DMA), comparable to the table (14--16) and slicing (35--36) overhead, while the cost per word is 6 (CPU) or 5 (DMA) cycles versus 40 for the lookup table and 23 for slicing-by-4 (CRC-32). Consequently the hardware wins from the first word on. This holds under the best-case assumptions stated below; a break-even appears as soon as the peripheral must be reconfigured for each call, which we did not measure.

\subsection{Effect of the algorithm}
The non-reflected CRC-8 benefits least. In hardware it needs a byte swap per word or byte-wise DMA, which results in 1.8 cycles per byte in the best case instead of 1.3 for CRC-32. In software its lookup table is already fast (8 cycles per byte), so slicing gains less. The speedup is therefore 3.0\x{} instead of 4.6--4.8\x{} at 4096 bytes.

\subsection{Comparison with the vendor note}
AN4187 reports 5.0 cycles per word with CPU feeding on an STM32F37x. On the STM32L432KC we measure 1567 cycles for 1024 bytes with the CPU (6.1 per word) and 1323 with DMA (5.2 per word), i.e.\ the same order of magnitude. The difference lies in the software reference: AN4187 gives 78\,094 cycles for the bitwise loop over 1024 bytes (76 per byte, Keil), whereas we measure 55\,313 cycles (54 per byte, GCC \texttt{-O2}). The factor of about 60 becomes 35 (CPU) or 42 (DMA) here. Against the lookup table (10\,256 cycles) it is 6.5\x{} and 7.8\x, and against slicing-by-4 (5923 cycles) it is 3.8\x{} and 4.5\x. The headline factor thus depends strongly on the software baseline.

\subsection{Memory}
The hardware variants need no tables. The lookup table requires 1\,KB (CRC-32), 512\,B (CRC-16) or 256\,B (CRC-8); slicing-by-4 needs four such tables, i.e.\ 4\,KB, 2\,KB and 1\,KB, plus the lookup table for the remaining bytes in our implementation (2.5\,KB and 1.25\,KB for CRC-16 and CRC-8). In our benchmark all tables are built at run time in RAM; as constant tables the same amount would reside in flash. Code size was not compared.

\subsection{CPU load with DMA}
DMA is only slightly faster than CPU access and, for CRC-8, slower. Its benefit is that the CPU is free during the transfer, which we did not measure. As a rough order of magnitude, if the CPU cost of configuring DMA and handling the interrupt were 295 cycles as stated in AN4187 for an STM32F37x \cite{an4187}, DMA would relieve the CPU only above about 176 bytes (compared with $31+1.5\,n$ cycles of CPU feeding). This estimate mixes platforms and is not a measurement.

\subsection{Threats to validity}
\emph{Best case.} Results are minima of 16 repetitions with warm instruction cache, data and tables in SRAM and interrupts disabled. If the data reside in flash, wait states slow down both sides; this was not measured.
\emph{Preconfigured peripheral.} Reconfiguring polynomial, initial value and reversal modes is not counted and becomes relevant when several algorithms or contexts (RTOS, interrupts) share the unit.
\emph{DMA.} Polling was used; interrupt overhead and freed CPU time are not included.
\emph{Software reference.} The software is straightforward C compiled with \texttt{-O2}, without assembly or manual optimization. Slicing-by-8/16, tables in flash and optimized libraries were not examined and may reduce the speedups. Hardware-accelerated or hand-tuned libraries could change the ratio.
\emph{Block lengths.} Only 4 to 4096 bytes and 4-byte-aligned buffers were measured; lengths below 4 bytes and unaligned buffers for the hardware variants are not covered.
\emph{Dispersion and generality.} We measured one device and one run, reporting only minima; dispersion is not documented. Other STM32 families, clock frequencies and flash settings were not studied, and the unit differs between families (e.g.\ F1, F2, F4 and L1 lack the programmable polynomial and bit reversal according to AN4187). The HAL function \texttt{HAL\_CRC\_Calculate()} was omitted on purpose (see Section~III-B), so the results describe direct register access; HAL-based code will be slower, especially for short blocks. Energy consumption was not measured.

\section{Conclusion}
On the STM32L432KC the CRC peripheral, once configured, is faster than every measured software variant down to a block size of four bytes. At 4096 bytes it is 4.6\x, 4.8\x{} and 3.0\x{} faster than slicing-by-4 for CRC-32, CRC-16/MODBUS and CRC-8, and 7.9\x, 8.7\x{} and 4.5\x{} faster than a lookup table. The often cited factor of 60 applies to a bitwise reference and shrinks to 4--5\x{} against slicing-by-4. The non-reflected CRC-8 profits least because of the missing input bit reversal. DMA offers little benefit for the run time itself and none for CRC-8. For designs that reconfigure the peripheral frequently, or that use DMA primarily to free the CPU, the conclusions have to be re-evaluated; these are the next steps, together with other STM32 families and quantifying the HAL overhead.

\section*{Code Availability}
The benchmark source code is released under the MIT license. Repository: \url{https://github.com/htwk-bausch/stm32_crc-benchmark}.

\appendix[Measured data]
Tables~\ref{tab:app16} and \ref{tab:app8} list the cycles per call for CRC-16/MODBUS and CRC-8 (same conditions as Table~\ref{tab:crc32}).

\begin{table}[h]
\caption{CRC-16/MODBUS: cycles per call}
\label{tab:app16}
\centering\footnotesize
\setlength{\tabcolsep}{3.5pt}
\begin{tabular}{rrrrrrr}
\toprule
& \multicolumn{3}{c}{Software} & \multicolumn{3}{c}{Hardware}\\
\cmidrule(lr){2-4}\cmidrule(lr){5-7}
Bytes & \var{bitw.} & \var{table} & \var{slice4} & \var{hw\_cpu} & \var{hw\_x4} & \var{hw\_dma}\\
\midrule
4 & 262 & 58 & 59 & 37 & 51 & 48\\
6 & 386 & 80 & 79 & 50 & 64 & 64\\
8 & 510 & 102 & 83 & 43 & 57 & 53\\
13 & 820 & 157 & 117 & 57 & 71 & 68\\
16 & 1006 & 190 & 131 & 55 & 72 & 63\\
32 & 1998 & 366 & 227 & 79 & 96 & 83\\
64 & 3982 & 718 & 419 & 127 & 144 & 123\\
128 & 7950 & 1422 & 803 & 223 & 240 & 203\\
256 & 15886 & 2830 & 1571 & 415 & 432 & 363\\
512 & 31758 & 5646 & 3107 & 799 & 816 & 683\\
1024 & 63502 & 11278 & 6179 & 1567 & 1584 & 1323\\
4096 & 253966 & 45070 & 24611 & 6175 & 6192 & 5163\\
\bottomrule
\end{tabular}
\end{table}

\begin{table}[h]
\caption{CRC-8 (polynomial 0x07): cycles per call}
\label{tab:app8}
\centering\footnotesize
\setlength{\tabcolsep}{3.5pt}
\begin{tabular}{rrrrrrr}
\toprule
& \multicolumn{3}{c}{Software} & \multicolumn{3}{c}{Hardware}\\
\cmidrule(lr){2-4}\cmidrule(lr){5-7}
Bytes & \var{bitw.} & \var{table} & \var{slice4} & \var{hw\_cpu} & \var{hw\_x4} & \var{hw\_dma}\\
\midrule
4 & 257 & 47 & 57 & 39 & 54 & 57\\
6 & 381 & 63 & 73 & 53 & 67 & 67\\
8 & 505 & 79 & 78 & 47 & 62 & 77\\
13 & 815 & 119 & 107 & 63 & 78 & 102\\
16 & 1001 & 143 & 120 & 63 & 78 & 117\\
32 & 1993 & 271 & 204 & 95 & 106 & 197\\
64 & 3977 & 527 & 372 & 159 & 162 & 357\\
128 & 7945 & 1039 & 708 & 287 & 274 & 677\\
256 & 15881 & 2063 & 1380 & 543 & 498 & 1317\\
512 & 31753 & 4111 & 2724 & 1055 & 946 & 2597\\
1024 & 63497 & 8207 & 5412 & 2079 & 1842 & 5157\\
4096 & 253961 & 32783 & 21540 & 8223 & 7218 & 20517\\
\bottomrule
\end{tabular}
\end{table}

\end{document}